\documentclass[pdflatex,sn-nature]{sn-jnl}

\usepackage{graphicx}
\usepackage{multirow}
\usepackage{amsmath,amssymb,amsfonts}
\usepackage{amsthm}
\usepackage{mathrsfs}
\usepackage[title]{appendix}
\usepackage{xcolor}
\usepackage{textcomp}
\usepackage{manyfoot}
\usepackage{booktabs}
\usepackage{bm}
\usepackage{url}

\newcommand{\Eh}{\ensuremath{E_\mathrm{h}}}
\newcommand{\mEh}{\ensuremath{\mathrm{m}E_\mathrm{h}}}
\newcommand{\psci}{PS-SCI}
\newcommand{\Aset}{\mathcal{A}}
\newcommand{\Pool}{\mathcal{P}}
\newcommand{\Vsp}{\mathcal{V}}
\newcommand{\ket}[1]{\left|#1\right\rangle}
\newcommand{\bra}[1]{\left\langle#1\right|}
\newcommand{\HF}{\mathrm{HF}}
\newcommand{\Ntwo}{N$_2$}
\newcommand{\FeTwo}{[2Fe-2S]}
\newcommand{\FeFour}{[4Fe-4S]}
\newcommand{\Ssq}{\langle\hat{S}^2\rangle}
\newcommand{\Nhop}{N_\mathrm{hop}}

\DeclareFontFamily{U}{rsfs}{\skewchar\font127 }
\DeclareFontShape{U}{rsfs}{m}{n}{<-6> rsfs5 <6-8> rsfs7 <8-> rsfs10}{}
\begin{document}

\title[PS-SCI: classical product-space selection for SQD]{PS-SCI: Product-Space
Selected Configuration Interaction as the Classical Reference for Sample-based
Quantum Diagonalization}

\author*[1]{\fnm{Ankit} \sur{Khandelwal}}\email{khandelwal.ankit3@tcs.com}
\author[1]{\fnm{Nirmal} \sur{M R}}
\author[1]{\fnm{M Girish} \sur{Chandra}}

\affil[1]{\orgname{TCS Research, Tata Consultancy Services Limited},
\country{India}}

\abstract{Sample-based quantum diagonalization (SQD) and its randomized
Krylov variant SqDRIFT use a quantum processor to select $M$ spin-resolved
half-strings and diagonalize the Hamiltonian classically in their product
space of dimension $d = M^2$. The accuracy of these methods is therefore set
by which half-strings are chosen, yet it has not been possible to ask how
good a product-space subspace of given dimension can be, because existing
selected-configuration-interaction methods do not build product-structured
subspaces. Here, we introduce product-space selected configuration
interaction (\psci{}), a deterministic classical method that selects the $M$
half-strings directly for the product space. \psci{} starts from an
integral-based selection and refines it with perturbative pair weights
computed from the current subspace eigenvector, accepting only steps that
lower the variational energy. An optional spin-closure step keeps the
dimension at most $M^2$ while making the subspace closed under $\hat{S}^2$,
which gives $\Ssq \le 2\times10^{-13}$ in all calculations, and
Epstein--Nesbet perturbation theory is applied on top. We compare \psci{}
with SQD and SqDRIFT for \Ntwo{}, coronene, \FeTwo{} and \FeFour{}. For
\FeFour{}, \psci{} lies 0.22~\Eh{} below SQD at $d = 1.6\times10^7$, and
already at $d \le 10^6$ it lies 0.14~\Eh{} below SQD at $d = 10^8$; for
\FeTwo{} it reaches 4.4~\mEh{} of the DMRG energy at $d \le 2.5\times10^7$;
for coronene it lies 7.3~\mEh{} below SqDRIFT at $d \le 9\times10^6$ versus
$d = 10^7$; and for \Ntwo{} it lies 3.7--8.6~\mEh{} below SqDRIFT run on
\texttt{ibm\_boston} at the same $M$ and reaches 0.32~\mEh{} of DMRG. These
results show that product-space subspaces are far more capable than the
sample-based subspaces suggest, and \psci{} turns the question of whether
quantum samples add value into a reproducible, quantitative test at fixed
subspace dimension.}


\maketitle

\section{Introduction}\label{sec:intro}

Quantum-selected configuration interaction (QSCI)~\cite{kanno2026qsci} and
sample-based quantum diagonalization (SQD)~\cite{robledo2025sqd} use a
quantum processor to propose important electronic configurations. The Hamiltonian
is then projected onto the subspace they span and diagonalized classically.
In SQD, the sampled bitstrings are split into their $\alpha$ and $\beta$
halves, and the subspace is the product $\Aset \times \Aset$ of a set $\Aset$
of $M$ unique half-strings, so that its dimension is $d = M^2$. With
configuration recovery and distributed diagonalization, SQD has been applied to
active spaces of up to 36 orbitals (77 qubits) and subspace dimensions of
$10^8$~\cite{robledo2025sqd,shirakawa2025closed}.
SqDRIFT~\cite{piccinelli2025sqdrift}, the randomized variant of sample-based
Krylov quantum diagonalization~\cite{yu2025skqd}, samples time-evolved
states instead of an approximate ground state such as the local unitary
cluster Jastrow ansatz~\cite{motta2023lucj}, which addresses the tendency of
ground-state circuits to miss important
configurations~\cite{reinholdt2025critical}.

Because the projected Hamiltonian is diagonalized exactly on a classical computer, the accuracy of these methods
is determined primarily by the choice of $\Aset$. Hence, any claim that the samples derived from a quantum processor are
useful must be measured against the best classical choice of $\Aset$ at the
same $M$. Classical selected configuration interaction (SCI) methods, from
CIPSI~\cite{huron1973cipsi} to adaptive sampling CI~\cite{tubman2016asci} and
heat-bath CI~\cite{holmes2016hci,sharma2017shci,smith2017casscf}, are the
natural comparison, but they select individual determinants directly rather than
half-strings. An SCI wavefunction with $d$ determinants and an SQD subspace
with $d = M^2$ determinants are therefore not equivalent: the SCI space is
not a product space, and the product of its half-strings is usually much
larger than $d$. Reinholdt \emph{et al.}~\cite{reinholdt2025critical} showed
that sampling the ground state is an inefficient way to build QSCI
subspaces, but a classical method that optimizes the product space itself,
at the same fixed dimension, has been missing. Without it, two very
different explanations for a large SQD error cannot be told apart: either
the product-space ansatz is too restrictive at the given dimension, or the
samples select the relatively less relevant half-strings.

Here, we introduce product-space selected configuration interaction
(\psci{}), a classical method that selects $\Aset$ for the product space at
fixed $M$. \psci{} (i) starts from half-strings chosen with Epstein--Nesbet
pair weights relative to Hartree--Fock (HF); (ii) refines $\Aset$ iteratively
with pair weights from the current subspace eigenvector and accepts a step
only if the variational energy decreases; (iii) optionally replaces
$\Aset \times \Aset$ by a spin-closed space of at most $M^2$ determinants
built from the configurations of $\Aset \times \Aset$; and (iv) adds
deterministic Epstein--Nesbet second-order perturbation theory (EN-PT2).
Product-space \psci{} subspaces have exactly the same structure of their SQD
counterparts, and spin-closed ones obey the same dimension bound, so the
energies can be compared directly, and \psci{} answers the question of how
good a product-space subspace of a given dimension can be made without a
quantum computer.

We find that the answer differs substantially from what the sample-based
results suggest. At equal or smaller dimension, \psci{} reaches ground-state energies
from tens to hundreds of m\Eh{} below the published SQD energies for the
iron--sulfur clusters, approaches density matrix renormalization group (DMRG) to within a few m\Eh{} for \FeTwo{}
and \Ntwo{}, and is lower than SqDRIFT for coronene from
$d \le 4\times10^6$, while giving pure singlet states. The product
structure is therefore not the main limitation of these quantum-sample
methods at the reported scales; the choice of half-strings is.

We demonstrate the accuracy of \psci{} by computing the ground-state energies of \Ntwo{} and coronene molecules, and \FeTwo{} and \FeFour{} clusters, and compare it
with the original SQD~\cite{robledo2025sqd} and
SqDRIFT~\cite{piccinelli2025sqdrift} methods. We deliberately restrict the
comparison to these two methods and to fixed subspace dimension, the setting
in which a classical reference is most directly informative; extensions of
both the quantum and the classical methods are discussed in
Section~\ref{sec:discussion}.

\section{Results}\label{sec:results}

\subsection{Product-space selected configuration interaction}\label{sec:overview}

\begin{figure}
\centering
\includegraphics[width=.85\textwidth]{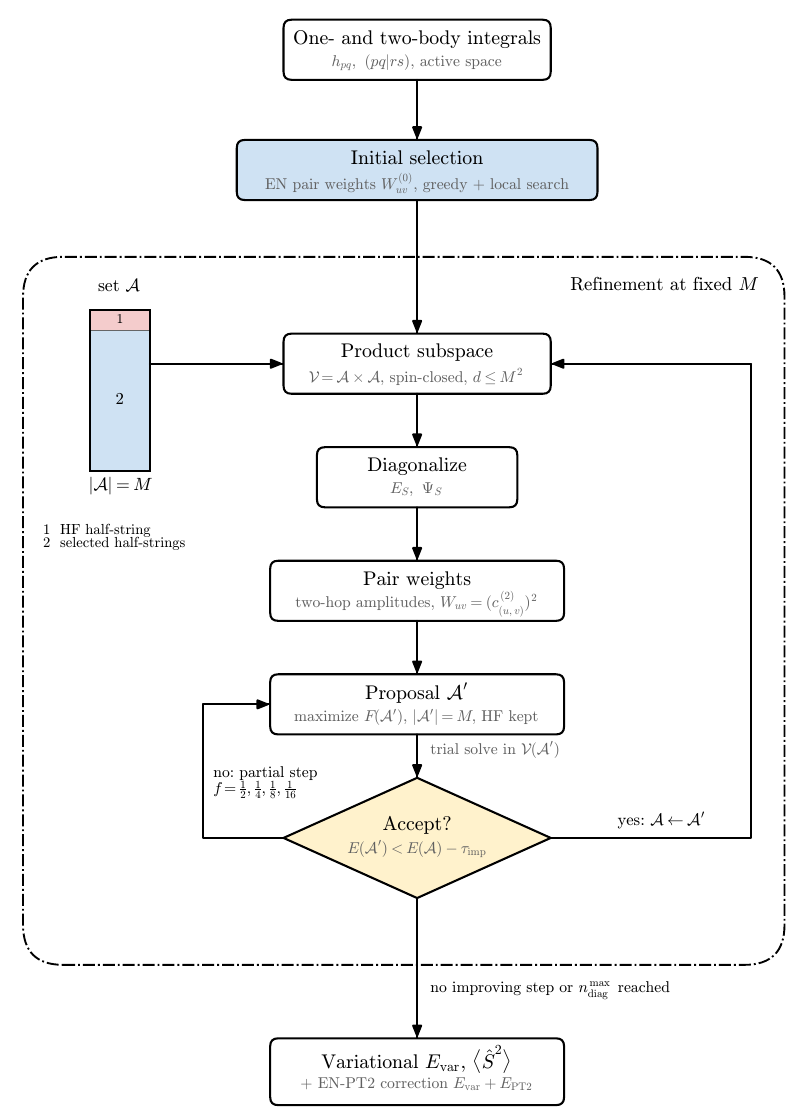}
\caption{\textbf{Workflow of product-space selected configuration
interaction.} From the active-space integrals, an initial set $\Aset$ of $M$
half-strings is selected with HF-referenced Epstein--Nesbet pair weights
$W^{(0)}_{uv}$ by greedy addition and local search (or nested on the
optimized set of the previous $M$). The set always contains the HF
half-string (1) together with the selected half-strings (2). Inside the
refinement loop (dash-dotted frame), the Hamiltonian is projected onto the
product space $\Aset\times\Aset$ or its spin-closed counterpart with
$d\le M^2$ and diagonalized, warm-started from the previous eigenvector.
Two-hop pair weights $W_{uv}$ from the eigenvector score candidate
half-strings, and a new set $\Aset'$ of size $M$ that maximizes
$F(\Aset')=\sum_{u,v\in\Aset'}W_{uv}$ is proposed. The proposal is solved in
$\Vsp(\Aset')$ and accepted if the energy decreases by more than
$\tau_\mathrm{imp}$; otherwise partial steps exchanging a fraction $f$ of the
differing half-strings are tried. When no step lowers the energy or the
budget $n_\mathrm{diag}^\mathrm{max}$ is reached, the variational energy,
exact $\Ssq$ and EN-PT2 correction are reported.}\label{fig:workflow}
\end{figure}

Figure~\ref{fig:workflow} shows the \psci{} workflow; all symbols are
defined in Section~\ref{sec:m-notation} and Table~\ref{tab:notation}. For an
active space of $n$ spatial orbitals with $N_\alpha = N_\beta =
N_\mathrm{occ}$ electrons, a determinant is a pair $D = (u, v)$ of an
$\alpha$ half-string $u$ and a $\beta$ half-string $v$, and for a set $\Aset$
of $M$ half-strings the product space $\Aset \times \Aset$ has dimension
$d = M^2$, as in SQD with shared $\alpha$/$\beta$
strings~\cite{robledo2025sqd}. The HF half-string is always kept in $\Aset$.

The initial set $\Aset_0$ is selected from the one- and two-electron
integrals of the original active space Hamiltonian (Methods, Section~\ref{sec:m-init}). Each refinement
iteration then diagonalizes the Hamiltonian in the current subspace, builds
a pool $\Pool$ of candidate half-strings within two excitations of $\Aset$,
and assigns every pair $(u, v) \in \Pool \times \Pool$ a weight $W_{uv}$ that
estimates the squared coefficient of the determinant $(u, v)$ in the ground
state (Section~\ref{sec:m-refine}). A greedy maximization of
$F(\Aset') = \sum_{u,v \in \Aset'} W_{uv}$ proposes a new set $\Aset'$ of the
same size $M$. The proposal is accepted only if the subspace energy decreases
by more than $\tau_\mathrm{imp}$; otherwise, partial steps that exchange only
a fraction of the half-strings are tried. The loop stops when no step lowers
the energy or a budget of $n_\mathrm{diag}^\mathrm{max}$ diagonalizations is
reached. Accepted energies therefore decrease monotonically and remain
variational upper bounds. For a sequence of increasing $M$, each
calculation can start from the optimized set of the previous one
(Section~\ref{sec:m-nested}). EN-PT2 is evaluated for the final eigenpair
(Section~\ref{sec:m-pt2}).

\subsection{Benchmark systems and comparison protocol}\label{sec:systems}

Table~\ref{tab:systems} lists the four systems. Coronene (24e, 24o)/cc-pVDZ
is the SqDRIFT benchmark of Ref.~\cite{piccinelli2025sqdrift}, and the
\FeTwo{} (30e, 20o) and \FeFour{} (54e, 36o) clusters with the TZP-DKH basis
are the SQD benchmarks of Ref.~\cite{robledo2025sqd}. For these three
systems, SQD and SqDRIFT energies from the original works are used. In
addition, we ran SqDRIFT on the IBM quantum processor \texttt{ibm\_boston}
for \Ntwo{}, \FeTwo{} and \FeFour{}, with $1.8\times10^6$ shots per system.
For \Ntwo{}, we use the complete cc-pVDZ space with all 14 electrons in 28
orbitals at $R = 3.0$~\AA{}. This active space differs from the frozen-core
(10e, 26o) space used for \Ntwo{} in Ref.~\cite{robledo2025sqd}, so the
published SQD energies cannot be compared with ours, and our SqDRIFT
calculations are the quantum-sample-based comparison for this system. The
\Ntwo{} reference is the DMRG energy with bond dimension 6000,
$-108.96151$~\Eh{}~\cite{qat267}.

The subspace dimension $d$ is defined slightly differently in each method.
In SQD, $d$ is the dimension of the product space of the sampled $\alpha$
and $\beta$ strings of one batch, extended to closure under spin inversion,
and the lowest energy over the batches is reported~\cite{robledo2025sqd}.
In our SqDRIFT calculations, $d = M^2$ as in SQD. In
Ref.~\cite{piccinelli2025sqdrift}, the coronene SqDRIFT energies at
dimension $d$ are obtained by diagonalizing the full sampled subspace once,
ordering the resulting wavefunction by the magnitude of its coefficients and
re-evaluating the energy in the nested subspaces of the $d$ largest
determinants; these subspaces are not product spaces. For \psci{}, $d = M^2$
for the product space and $d \le M^2$ for the spin-closed space. A
determinant-truncated subspace of dimension $d$ is not constrained to a
product structure, so the comparison with the coronene SqDRIFT data at equal
$d$ is, if anything, favourable to SqDRIFT.

\begin{table}
\caption{Benchmark systems. $N_\mathrm{det}$ is the number of determinants
in the complete $S_z = 0$ space, $M$ the range of half-string numbers used in
\psci{}, and $d_\mathrm{max} = M_\mathrm{max}^2$ the largest \psci{}
subspace dimension.}\label{tab:systems}
\footnotesize\begin{tabular}{@{}llccccc@{}}
\toprule
System & Basis & Active space & Qubits & $N_\mathrm{det}$ & $M$ & $d_\mathrm{max}/N_\mathrm{det}$\\
\midrule
\Ntwo{} ($R = 3.0$~\AA) & cc-pVDZ & (14e, 28o) & 56 & $1.40\times10^{12}$ & 5000--9000 & $5.8\times10^{-5}$\\
Coronene & cc-pVDZ & (24e, 24o) & 48 & $7.31\times10^{12}$ & 1000--5000 & $3.4\times10^{-6}$\\
\FeTwo{} & TZP-DKH & (30e, 20o) & 40 & $2.40\times10^{8}$ & 1000--5000 & $1.0\times10^{-1}$\\
\FeFour{} & TZP-DKH & (54e, 36o) & 72 & $8.86\times10^{15}$ & 1000--5000 & $2.8\times10^{-9}$\\
\botrule
\end{tabular}
\end{table}

\subsection{Coronene}\label{sec:coronene}

\begin{figure}
\centering
\includegraphics[width=\textwidth]{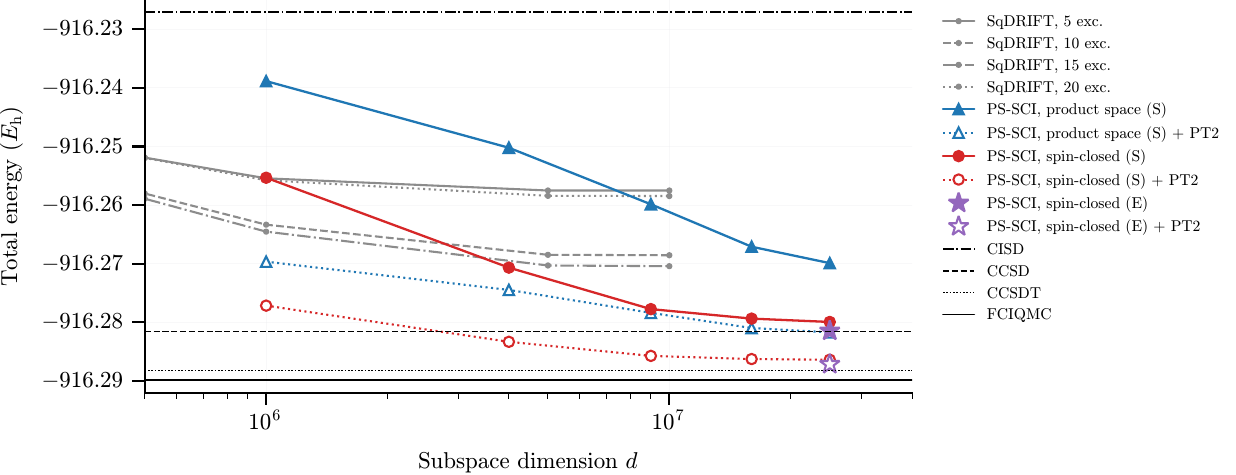}
\caption{\textbf{Coronene energies as a function of subspace
dimension.} Coronene (24e, 24o)/cc-pVDZ. SqDRIFT for 5, 10, 15 and 20
excitations per randomized circuit (grey lines) and CISD, CCSD, CCSDT and
FCIQMC references are from Ref.~\cite{piccinelli2025sqdrift}; these SqDRIFT
energies at dimension $d$ are evaluated in the subspaces of the $d$ largest
determinants of one diagonalization. \psci{} in the product space (blue
triangles, $d = M^2$) and with spin closure (red circles, $d \le M^2$),
standard settings, without (filled) and with EN-PT2 (open); stars,
spin-closed \psci{} with extended settings at $M = 5000$.}\label{fig:coronene}
\end{figure}

Figure~\ref{fig:coronene} and Table~\ref{tab:coronene} compare \psci{} with
SqDRIFT for coronene. At $d = 10^6$, SqDRIFT is lower than \psci{}: the best
SqDRIFT energy, $-916.26452$~\Eh{} (15 excitations), lies 9.2~\mEh{} below
spin-closed \psci{} and 25.7~\mEh{} below \psci{} in the plain product space.
SqDRIFT, however, improves by only 0.12~\mEh{} between $d = 5\times10^6$ and
$10^7$, whereas the \psci{} energy continues to decrease with $M$. Already at
$d \le 4\times10^6$, spin-closed \psci{} ($-916.27066$~\Eh{}) is lower than
SqDRIFT at $d = 5\times10^6$ ($-916.27029$~\Eh{}), and at
$d \le 9\times10^6$ it gives $-916.27774$~\Eh{}, 7.3~\mEh{} below the best
SqDRIFT energy at $d = 10^7$ ($-916.27041$~\Eh{}). With extended refinement
settings (Table~\ref{tab:runs}), spin-closed \psci{} at $M = 5000$ gives
$-916.28145$~\Eh{}, 1.5~\mEh{} below the standard-setting result at the same
$M$, 8.4~\mEh{} above FCIQMC and 0.11~\mEh{} above CCSD. With EN-PT2, it
gives $-916.28715$~\Eh{}, 5.6~\mEh{} below CCSD and 1.1~\mEh{} and
2.7~\mEh{} above CCSDT and FCIQMC, respectively.

\begin{table}
\caption{Coronene (24e, 24o)/cc-pVDZ total energies (\Eh) for all
calculations shown in Fig.~\ref{fig:coronene}. Reference energies and
SqDRIFT energies are from Ref.~\cite{piccinelli2025sqdrift}; SqDRIFT values
are for 15 excitations per randomized circuit, the lowest of the 5-, 10-,
15- and 20-excitation groups at each listed $d$. \psci{} values without PT2
are variational. $\Delta = E_\mathrm{var}-E_\mathrm{FCIQMC}$. Settings S and
E as in Table~\ref{tab:runs}.}\label{tab:coronene}
\footnotesize\begin{tabular}{@{}lcccc@{}}
\toprule
Method & $d$ & $E_\mathrm{var}$ & $E_\mathrm{var}+E_\mathrm{PT2}$ & $\Delta$ (\mEh)\\
\midrule
RHF~\cite{piccinelli2025sqdrift} & 1 & $-916.01449$ & -- & 275.34\\
CISD~\cite{piccinelli2025sqdrift} & -- & $-916.22705$ & -- & 62.78\\
CCSD~\cite{piccinelli2025sqdrift} & -- & $-916.28156$ & -- & 8.27\\
CCSDT~\cite{piccinelli2025sqdrift} & -- & $-916.28823$ & -- & 1.60\\
FCIQMC~\cite{piccinelli2025sqdrift} & -- & $-916.28983$ & -- & 0.00\\
\midrule
SqDRIFT, 15 excitations~\cite{piccinelli2025sqdrift} & $10^{6}$ & $-916.26452$ & -- & 25.31\\
SqDRIFT, 15 excitations~\cite{piccinelli2025sqdrift} & $5\times10^{6}$ & $-916.27029$ & -- & 19.54\\
SqDRIFT, 15 excitations~\cite{piccinelli2025sqdrift} & $10^{7}$ & $-916.27041$ & -- & 19.42\\
\midrule
\psci{}, product space, S ($M=1000$) & $10^{6}$ & $-916.23884$ & $-916.26965$ & 50.99\\
\psci{}, product space, S ($M=2000$) & $4\times10^{6}$ & $-916.25021$ & $-916.27446$ & 39.62\\
\psci{}, product space, S ($M=3000$) & $9\times10^{6}$ & $-916.25985$ & $-916.27838$ & 29.98\\
\psci{}, product space, S ($M=4000$) & $1.6\times10^{7}$ & $-916.26709$ & $-916.28096$ & 22.74\\
\psci{}, product space, S ($M=5000$) & $2.5\times10^{7}$ & $-916.26989$ & $-916.28171$ & 19.94\\
\psci{}, spin-closed, S ($M=1000$) & $\le 10^{6}$ & $-916.25532$ & $-916.27715$ & 34.51\\
\psci{}, spin-closed, S ($M=2000$) & $\le 4\times10^{6}$ & $-916.27066$ & $-916.28332$ & 19.17\\
\psci{}, spin-closed, S ($M=3000$) & $\le 9\times10^{6}$ & $-916.27774$ & $-916.28572$ & 12.09\\
\psci{}, spin-closed, S ($M=4000$) & $\le 1.6\times10^{7}$ & $-916.27936$ & $-916.28626$ & 10.47\\
\psci{}, spin-closed, S ($M=5000$) & $\le 2.5\times10^{7}$ & $-916.27993$ & $-916.28637$ & 9.90\\
\psci{}, spin-closed, E ($M=5000$) & $\le 2.5\times10^{7}$ & $-916.28145$ & $-916.28715$ & 8.38\\
\botrule
\end{tabular}
\end{table}

\subsection{Nitrogen molecule}\label{sec:n2}

\begin{figure}
\centering
\includegraphics[width=\textwidth]{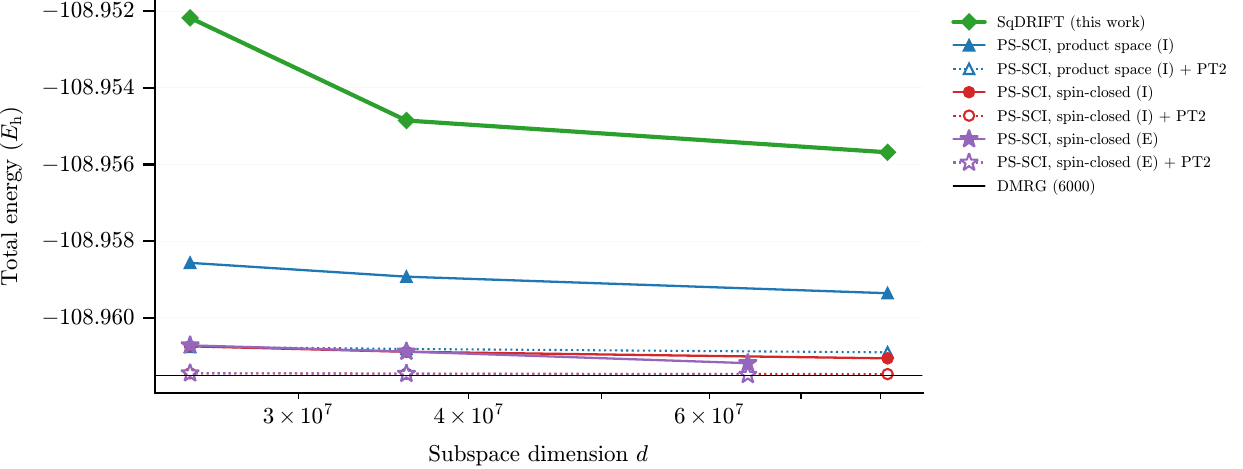}
\caption{\textbf{\Ntwo{} energies as a function of subspace
dimension.} \Ntwo{} (14e, 28o)/cc-pVDZ at $R = 3.0$~\AA{}. SqDRIFT on
\texttt{ibm\_boston} (green diamonds, $d = M^2$), \psci{} in the product
space (blue triangles) and with spin closure (red circles), intermediate
settings, and spin-closed \psci{} with extended settings (stars), without
(filled) and with EN-PT2 (open), for $M = 5000$, 6000 and 9000 (extended
settings: 5000, 6000 and 8000). The horizontal line is the DMRG energy (bond
dimension 6000)~\cite{qat267}.}\label{fig:n2}
\end{figure}

For \Ntwo{} at $R = 3.0$~\AA{} (Fig.~\ref{fig:n2}, Table~\ref{tab:n2}),
SqDRIFT on \texttt{ibm\_boston} gives $-108.95217$, $-108.95485$ and
$-108.95568$~\Eh{} at $M = 5000$, 6000 and 9000 ($d = M^2$), 9.3, 6.7 and
5.8~\mEh{} above DMRG. \psci{} in the same product space gives energies 6.4,
4.1 and 3.7~\mEh{} lower at the same $M$, and spin-closed \psci{} 8.6, 6.0
and 5.4~\mEh{} lower. At $M = 9000$, spin-closed \psci{} gives
$-108.96106$~\Eh{}, 0.45~\mEh{} above DMRG, and with EN-PT2
$-108.96147$~\Eh{}, 0.036~\mEh{} above DMRG. Extended settings change the
spin-closed energies at $M = 5000$ and 6000 by less than 0.03~\mEh{}, but
continuing the extended-setting sequence to $M = 8000$ gives
$-108.96119$~\Eh{}, 0.32~\mEh{} above DMRG and 0.13~\mEh{} below the
intermediate-setting result at $M = 9000$ with a 21\% smaller subspace;
with EN-PT2 it is 0.016~\mEh{} above DMRG.

\begin{table}
\caption{\Ntwo{} (14e, 28o)/cc-pVDZ total energies (\Eh) at $R=3.0$~\AA{}
for $M = 5000$, 6000 and 9000, and the extended-setting result at
$M = 8000$. SqDRIFT is from this work (\texttt{ibm\_boston}, $d=M^2$).
$\Delta = E_\mathrm{var}-E_\mathrm{DMRG}$. Settings I and E as in
Table~\ref{tab:runs}.}\label{tab:n2}
\footnotesize\begin{tabular}{@{}lcccc@{}}
\toprule
Method & $d$ & $E_\mathrm{var}$ & $E_\mathrm{var}+E_\mathrm{PT2}$ & $\Delta$ (\mEh)\\
\midrule
DMRG (6000)~\cite{qat267} & -- & $-108.96151$ & -- & 0.00\\
\midrule
SqDRIFT, this work ($M=5000$) & $2.5\times10^{7}$ & $-108.95217$ & -- & 9.34\\
SqDRIFT, this work ($M=6000$) & $3.6\times10^{7}$ & $-108.95485$ & -- & 6.66\\
SqDRIFT, this work ($M=9000$) & $8.1\times10^{7}$ & $-108.95568$ & -- & 5.83\\
\midrule
\psci{}, product space, I ($M=5000$) & $2.5\times10^{7}$ & $-108.95857$ & $-108.96076$ & 2.94\\
\psci{}, product space, I ($M=6000$) & $3.6\times10^{7}$ & $-108.95893$ & $-108.96082$ & 2.58\\
\psci{}, product space, I ($M=9000$) & $8.1\times10^{7}$ & $-108.95936$ & $-108.96091$ & 2.15\\
\midrule
\psci{}, spin-closed, I ($M=5000$) & $\le 2.5\times10^{7}$ & $-108.96075$ & $-108.96145$ & 0.76\\
\psci{}, spin-closed, I ($M=6000$) & $\le 3.6\times10^{7}$ & $-108.96089$ & $-108.96146$ & 0.62\\
\psci{}, spin-closed, I ($M=9000$) & $\le 8.1\times10^{7}$ & $-108.96106$ & $-108.96147$ & 0.45\\
\midrule
\psci{}, spin-closed, E ($M=5000$) & $\le 2.5\times10^{7}$ & $-108.96072$ & $-108.96145$ & 0.79\\
\psci{}, spin-closed, E ($M=6000$) & $\le 3.6\times10^{7}$ & $-108.96089$ & $-108.96146$ & 0.62\\
\psci{}, spin-closed, E ($M=8000$) & $\le 6.4\times10^{7}$ & $-108.96119$ & $-108.96149$ & 0.32\\
\botrule
\end{tabular}
\end{table}

\subsection{Iron--sulfur clusters}\label{sec:fes}

For \FeFour{} (Fig.~\ref{fig:fe4s4}, Table~\ref{tab:fes}), SQD gives
$\approx-326.592$, $\approx-326.603$ and $\approx-326.645$~\Eh{} at
$d = 9\times10^6$, $1.6\times10^7$ and $10^8$, respectively (lowest energy
over $K = 100$ batches)~\cite{robledo2025sqd}. These energies lie only
45--98~\mEh{} below RHF and 97--150~\mEh{} above CISD. Our SqDRIFT
calculation gives $-326.73387$~\Eh{} at $M = 5000$, 8.3~\mEh{} above CISD.
Spin-closed \psci{} lies below CISD at every $M$: at $d \le 10^6$ it gives
$-326.78202$~\Eh{}, 137~\mEh{} below SQD at $d = 10^8$, and at
$d \le 9\times10^6$ and $1.6\times10^7$ (setting E) it gives $-326.81778$ and
$-326.82722$~\Eh{}, 226 and 224~\mEh{} below SQD at the same dimension. The
refinement settings matter for this system: setting E at $M = 4000$ is
3.5~\mEh{} lower than setting S at $M = 5000$ ($-326.82374$~\Eh{}), although
its subspace is 36\% smaller. Both lie about 90~\mEh{} below our SqDRIFT
result at $d = 2.5\times10^7$. All of these energies remain far from the
DMRG reference, $-327.23964$~\Eh{}~\cite{li2017spmps}: \psci{} lies
412~\mEh{} above it at $M = 4000$, and 378~\mEh{} above it with EN-PT2, so
\FeFour{} in a (54e, 36o) space is not converged at these subspace
dimensions by any of the methods.

\begin{figure}
\centering
\includegraphics[width=\textwidth]{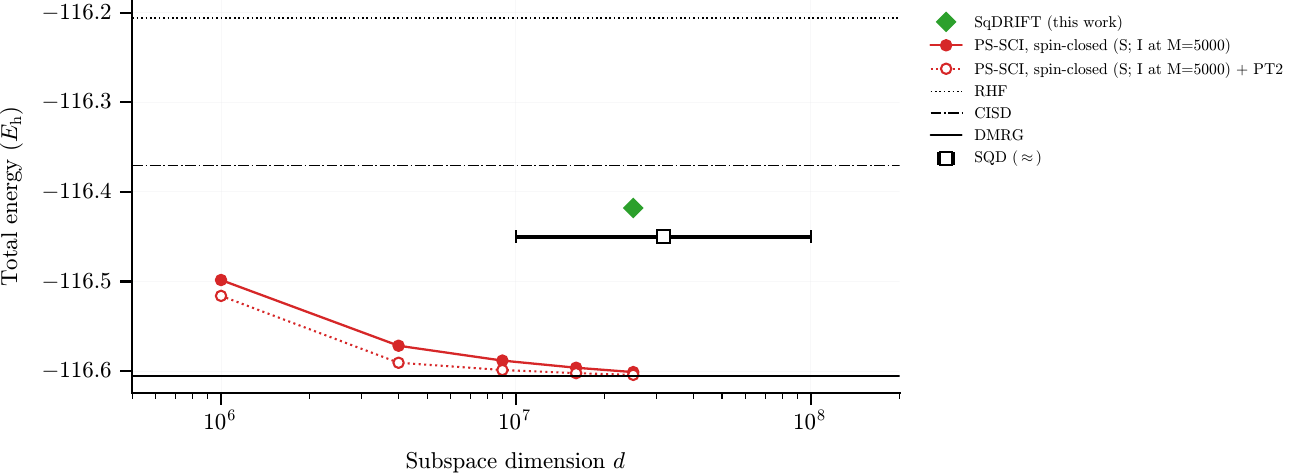}
\caption{\textbf{\FeTwo{} energies as a function of subspace
dimension.} \FeTwo{} (30e, 20o)/TZP-DKH. Lowest SQD energy of
Ref.~\cite{robledo2025sqd} (open square, estimated from Fig.~4b of that
work; the horizontal bar spans $d = 10^7$--$10^8$), SqDRIFT on
\texttt{ibm\_boston} (green diamond) and spin-closed \psci{} without
(filled) and with EN-PT2 (open). Horizontal lines mark RHF, CISD and
DMRG~\cite{li2017spmps}.}\label{fig:fe2s2}
\end{figure}

\begin{figure}
\centering
\includegraphics[width=\textwidth]{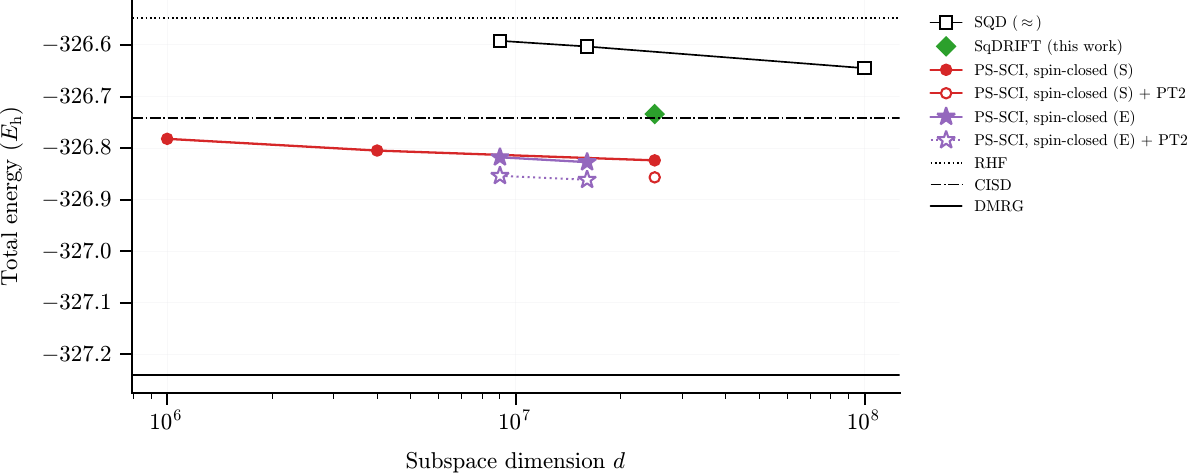}
\caption{\textbf{\FeFour{} energies as a function of subspace
dimension.} \FeFour{} (54e, 36o)/TZP-DKH. SQD from Ref.~\cite{robledo2025sqd}
(squares, lowest energy over $K = 100$ batches, read from Fig.~S12b of that
work), SqDRIFT on \texttt{ibm\_boston} (green diamond) and spin-closed
\psci{} with standard (circles) and extended settings (stars), without
(filled) and with EN-PT2 (open). Horizontal lines mark RHF, CISD and
DMRG~\cite{li2017spmps}.}\label{fig:fe4s4}
\end{figure}

For \FeTwo{} (Fig.~\ref{fig:fe2s2}, Table~\ref{tab:fes}), the lowest SQD
energies in Ref.~\cite{robledo2025sqd} are $\approx-116.45$~\Eh{} at
subspace dimensions of $10^7$--$10^8$, about 0.15~\Eh{} above the DMRG
energy~\cite{li2017spmps}, and our SqDRIFT calculation gives
$-116.41806$~\Eh{} at $M = 5000$. Spin-closed \psci{} gives
$-116.49839$~\Eh{} at $d \le 10^6$, about 48~\mEh{} below the SQD energy at
a 10- to 100-fold smaller subspace, and $-116.60116$~\Eh{} at
$d \le 2.5\times10^7$, 183~\mEh{} below SqDRIFT at the same $M$ and
4.4~\mEh{} above DMRG ($-116.60561$~\Eh{}). EN-PT2 reduces the difference
to DMRG to 1.4~\mEh{}. The largest \FeTwo{} subspace contains at most 10\%
of the complete determinant space.

Ref.~\cite{robledo2025sqd} reports the SQD energies of the iron--sulfur
clusters only graphically; values read from its figures are marked with
$\approx$ throughout. The \FeFour{} values above were read from the
converged lines in Fig.~S12b of that work (uncertainty about 2~\mEh{}), and
the \FeTwo{} value was estimated from the energy--variance plots in its
Fig.~4b (uncertainty about 5~\mEh{}); the RHF, CISD and DMRG lines in that
figure agree with our reference values, which confirms the energy scale.

\begin{table}
\caption{Iron--sulfur cluster total energies (\Eh) for all calculations
shown in Figs.~\ref{fig:fe2s2} and \ref{fig:fe4s4}. SqDRIFT is from this work
(\texttt{ibm\_boston}, $d=M^2$). All \psci{} values are spin-closed;
settings as in Table~\ref{tab:runs}.
$\Delta = E_\mathrm{var}-E_\mathrm{DMRG}$.}\label{tab:fes}
\footnotesize\begin{tabular}{@{}llcccc@{}}
\toprule
System & Method & $d$ & $E_\mathrm{var}$ & $E_\mathrm{var}+E_\mathrm{PT2}$ & $\Delta$ (\mEh)\\
\midrule
\multirow{10}{*}{\FeTwo{}} & RHF, this work & 1 & $-116.20582$ & -- & 399.8\\
 & CISD, this work & -- & $-116.37056$ & -- & 235.0\\
 & DMRG~\cite{li2017spmps} & -- & $-116.60561$ & -- & 0.0\\
 & SQD~\cite{robledo2025sqd}$^a$ & $10^7$--$10^8$ & $\approx -116.45$ & -- & $\approx 156$\\
 & SqDRIFT, this work ($M=5000$) & $2.5\times10^{7}$ & $-116.41806$ & -- & 187.6\\
 & \psci{}, S ($M=1000$) & $\le 10^{6}$ & $-116.49839$ & $-116.51609$ & 107.2\\
 & \psci{}, S ($M=2000$) & $\le 4\times10^{6}$ & $-116.57174$ & $-116.59073$ & 33.9\\
 & \psci{}, S ($M=3000$) & $\le 9\times10^{6}$ & $-116.58831$ & $-116.59882$ & 17.3\\
 & \psci{}, S ($M=4000$) & $\le 1.6\times10^{7}$ & $-116.59629$ & $-116.60233$ & 9.3\\
 & \psci{}, I ($M=5000$) & $\le 2.5\times10^{7}$ & $-116.60116$ & $-116.60422$ & 4.4\\
\midrule
\multirow{12}{*}{\FeFour{}} & RHF, this work & 1 & $-326.54742$ & -- & 692.2\\
 & CISD, this work & -- & $-326.74212$ & -- & 497.5\\
 & DMRG~\cite{li2017spmps} & -- & $-327.23964$ & -- & 0.0\\
 & SQD~\cite{robledo2025sqd}$^a$ & $9\times10^{6}$ & $\approx -326.592$ & -- & $\approx 648$\\
 & SQD~\cite{robledo2025sqd}$^a$ & $1.6\times10^{7}$ & $\approx -326.603$ & -- & $\approx 637$\\
 & SQD~\cite{robledo2025sqd}$^a$ & $10^{8}$ & $\approx -326.645$ & -- & $\approx 595$\\
 & SqDRIFT, this work ($M=5000$) & $2.5\times10^{7}$ & $-326.73387$ & -- & 505.8\\
 & \psci{}, S ($M=1000$) & $\le 10^{6}$ & $-326.78202$ & -- & 457.6\\
 & \psci{}, S ($M=2000$) & $\le 4\times10^{6}$ & $-326.80474$ & -- & 434.9\\
 & \psci{}, S ($M=5000$) & $\le 2.5\times10^{7}$ & $-326.82374$ & $-326.85667$ & 415.9\\
 & \psci{}, E ($M=3000$) & $\le 9\times10^{6}$ & $-326.81778$ & $-326.85381$ & 421.9\\
 & \psci{}, E ($M=4000$) & $\le 1.6\times10^{7}$ & $-326.82722$ & $-326.86138$ & 412.4\\
\botrule
\end{tabular}
\footnotetext[a]{$\approx$: read from figures of Ref.~\cite{robledo2025sqd}
(\FeTwo{}: Fig.~4b, uncertainty about 5~\mEh{}; \FeFour{}: Fig.~S12b,
lowest energy over $K=100$ batches, uncertainty about 2~\mEh{}).}
\end{table}

\subsection{Spin purity at fixed dimension}\label{sec:spin}

A product space $\Aset \times \Aset$ is closed under spin inversion but not,
in general, under $\hat{S}^2$: a spatial configuration with four or more
singly occupied orbitals is fully represented only if the half-strings of
all its recouplings are in $\Aset$. Eigenvectors of the projected
Hamiltonian can therefore be spin-contaminated. Table~\ref{tab:spin} shows
that this contamination is substantial for product spaces, whether selected
by \psci{} or sampled by SqDRIFT: $\Ssq$ is 0.017--0.029 for coronene and
2.20--2.48 for stretched \Ntwo{} with product-space \psci{}, and 1.26--1.78
(\Ntwo{}), 5.44 (\FeTwo{}) and 0.27 (\FeFour{}) with our SqDRIFT
calculations. With spin closure (Section~\ref{sec:m-spin}), $\Ssq$ is at
most $2\times10^{-13}$ in every calculation for all four systems, that is,
zero to numerical precision: the \psci{} ground states are pure singlets.
At the same $M$ and settings, spin closure also lowers the variational
energy, by 10.0--20.5~\mEh{} for coronene and 1.7--2.2~\mEh{} for \Ntwo{}.

\begin{table}
\caption{Spin purity, $\Ssq$, of the computed ground states (target
$\Ssq = 0$). Ranges are over all $M$ reported.}\label{tab:spin}
\footnotesize\begin{tabular}{@{}lccc@{}}
\toprule
System & SqDRIFT (this work) & \psci{}, product space & \psci{}, spin-closed\\
\midrule
\Ntwo{} & 1.26--1.78 & 2.20--2.48 & $\le 2.4\times10^{-14}$\\
Coronene & -- & 0.017--0.029 & $\le 1.0\times10^{-15}$\\
\FeTwo{} & 5.44 & -- & $\le 5.1\times10^{-14}$\\
\FeFour{} & 0.27 & -- & $\le 1.8\times10^{-13}$\\
\botrule
\end{tabular}
\end{table}

\subsection{Effect of refinement settings}\label{sec:settings}

Setting E combines a larger candidate pool and more two-hop intermediates
with a tighter acceptance threshold and eigensolver tolerance and, for
coronene and \FeFour{}, a nested start (Table~\ref{tab:runs}); the
improvements below reflect these changes together. For coronene at
$M = 5000$, setting E lowers the spin-closed energy by 1.5~\mEh{} relative
to setting S. For \FeFour{}, setting E at $M = 4000$ is lower than setting S
at $M = 5000$, so a better selection outweighs a 56\% larger subspace. For
\Ntwo{}, settings I and E agree to within 0.03~\mEh{} at $M = 5000$ and
6000, but setting E at $M = 8000$ is 0.13~\mEh{} lower than setting I at
$M = 9000$. Every S- and I-setting refinement terminated because no
proposal or partial step lowered the energy, not because of the
diagonalization budget. The reported \psci{} energies are therefore converged with respect
to the refinement loop for the given settings, but remain upper bounds that
can be lowered further with larger $P_\mathrm{max}$ and $\Nhop$, at higher
cost.

\subsection{Perturbative correction}\label{sec:pt2res}

EN-PT2 reduces the coronene error relative to FCIQMC from 8.4 to
2.7~\mEh{} for spin-closed \psci{} at $M = 5000$; for standard settings, the
PT2 correction decreases in magnitude from $-21.8$~\mEh{} at $M = 1000$ to
$-6.4$~\mEh{} at $M = 5000$. For the lowest variational energy of each
system, the correction is $-0.31$~\mEh{} for \Ntwo{} (setting E,
$M = 8000$), which brings the energy to 0.016~\mEh{} of DMRG, $-3.1$~\mEh{}
for \FeTwo{} ($M = 5000$) and $-34.2$~\mEh{} for \FeFour{} (setting E,
$M = 4000$), the last consistent with the large remaining gap to DMRG. The
PT2 sums are deterministic and include up to $4.7\times10^{10}$ external
determinants (\FeFour{}, $M = 5000$).

\section{Discussion}\label{sec:discussion}

We have introduced \psci{}, a classical method that selects the half-strings
of a product-space subspace deterministically at fixed $M$, and used it to
ask how good a product-space subspace of a given dimension can be. Because
its subspaces have the structure (product space) or at least the dimension
bound (spin-closed space) of those of SQD and SqDRIFT, the answer is
directly comparable with the sample-based results, and it separates two
sources of error that were previously entangled: the restriction to a
product space, and the choice of half-strings within it. For \FeTwo{},
\Ntwo{} and coronene, the product space itself is not the bottleneck at the
reported dimensions: for \FeTwo{}, \psci{} reaches 4.4~\mEh{} of DMRG with
at most 10\% of the determinant space, and for \Ntwo{} 0.32~\mEh{}. For
\FeFour{}, no method approaches DMRG at these dimensions, but \psci{} still
lies more than 0.2~\Eh{} below SQD at equal dimension, so the SQD subspaces
are far from the best product space available. For both iron--sulfur
clusters, \psci{} at $d \le 10^6$ is already lower than SQD at
$d \approx 10^8$. The large errors of the sample-based subspaces therefore
come mainly from which half-strings are selected.

This defines a concrete, reproducible test for any quantum sampling
procedure: it adds value for a given system and $M$ if it yields a lower
variational energy than \psci{} at the same $M$, or the same energy at
smaller $M$. Most of the sample-based subspaces considered here do not pass
this test. The exception is coronene at small dimension: SqDRIFT is lower
than \psci{} at $d = 10^6$, which shows that the samples carry useful
information, but its energy stops improving with dimension, and \psci{} is
lower from $d \le 4\times10^6$. \psci{} also yields pure singlet states at
no increase in dimension, whereas the sample-based product spaces are
spin-contaminated. Conversely, \psci{} provides a classical starting point
that quantum samples could augment rather than replace: because candidate
half-strings of any origin are scored on the same pair-weight scale,
recovered hardware half-strings can be merged into the candidate pool and
kept only if they lower the energy. Evaluating such hybrid selection is left
for future work.

The focus of this work is a comparison at fixed subspace dimension with a
shared product structure. This constraint is what makes the comparison with
SQD and SqDRIFT direct, but it is not required by the method.
Determinant-based SCI methods such as HCI~\cite{holmes2016hci} reach lower
energies for a given number of determinants because they are not
constrained to a product structure, and the same freedom is available to
\psci{}: relaxing the fixed dimension, the shared $\alpha$/$\beta$ set or the
product structure itself is expected to give lower energies. We have also
restricted the comparison to the original SQD and SqDRIFT methods; the
variants proposed since then can be compared in the same way.

Several limitations apply. The pair weights are perturbative estimates, and
the greedy selection is not guaranteed to find the optimal $\Aset$; the
accepted energy is guaranteed only not to increase. Spin closure at a fixed
budget removes determinants of low-weight configurations to make room for
complete spin multiplets, and the spin-closed space may contain
half-strings outside $\Aset$, so it is not itself a product space. For
\FeFour{}, neither \psci{} nor the sample-based methods approach the DMRG
energy at the subspace dimensions considered.

Future work will extend \psci{} in three directions. First, to
$M_s \neq 0$, with separate $\alpha$ and $\beta$ half-string sets and
corresponding pair weights. Second, to selecting full determinants (full
strings) directly rather than half-strings, which removes the product
structure. Third, to removing the fixed-dimension and product-space
constraints to obtain the lowest energy for a given computational effort.

\section{Methods}\label{sec:methods}

\subsection{Notation}\label{sec:m-notation}

The active space has $n$ spatial orbitals, labelled $p, q, r, s$
(occupied orbitals $i, j$ and virtual orbitals $a, b$ when the distinction
matters), and $N_\mathrm{occ}$ electrons of each spin. The active-space Hamiltonian is
\begin{equation}
\hat{H} = E_\mathrm{c} + \sum_{pq,\sigma} h_{pq}\,
\hat{a}^\dagger_{p\sigma}\hat{a}_{q\sigma}
+ \frac{1}{2}\sum_{pqrs,\sigma\tau} (pq|rs)\,
\hat{a}^\dagger_{p\sigma}\hat{a}^\dagger_{r\tau}\hat{a}_{s\tau}\hat{a}_{q\sigma},
\label{eq:ham}
\end{equation}
where $E_\mathrm{c}$ is the constant core energy (nuclear repulsion plus the
energy of the frozen core), $h_{pq}$ and $(pq|rs)$ are the one- and
two-electron integrals in chemists' notation, $\sigma, \tau \in
\{\alpha, \beta\}$, and $\hat{a}^\dagger_{p\sigma}$ ($\hat{a}_{p\sigma}$)
creates (annihilates) an electron in spin orbital $p\sigma$. All orbitals are
real. Total energies include $E_\mathrm{c}$.

A half-string $u$ is an $n$-bit integer whose bit $p$ is 1 when orbital $p$
is occupied; $x_p(u) \in \{0, 1\}$ denotes this occupation and $\bm{x}(u)$
the occupation vector. A determinant $D = (u, v)$ has $\alpha$ half-string
$u$ and $\beta$ half-string $v$, with all $\alpha$ operators ordered before
the $\beta$ operators. For a set $\Aset$ of $M$ half-strings, the product
space is $\Aset\times\Aset = \{(u, v): u, v \in \Aset\}$, and $\Vsp$ denotes
the variational space actually diagonalized, either $\Aset\times\Aset$ or its
spin-closed counterpart. The lowest eigenvalue of $\hat{H}$ projected onto
$\Vsp$ is the subspace energy $E_S$, with eigenvector
$\ket{\Psi_S} = \sum_{D \in \Vsp} c_D \ket{D}$. Matrix elements are written
$H_{DD'} = \bra{D}\hat{H}\ket{D'}$; $H_{DD}$ is therefore the diagonal
element, the energy expectation value of a single determinant, and is
evaluated in separable form,
\begin{equation}
H_{DD} = E_\mathrm{c} + s(u) + s(v) + \bm{x}(u)^{\mathsf{T}} \bm{J}\,
\bm{x}(v),
\label{eq:hdd}
\end{equation}
\begin{equation}
s(u) = \sum_p h_{pp}\, x_p(u) + \frac{1}{2}\sum_{pq} \left(J_{pq} -
K_{pq}\right) x_p(u)\, x_q(u),
\label{eq:sa}
\end{equation}
with Coulomb and exchange integrals $J_{pq} = (pp|qq)$ and
$K_{pq} = (pq|qp)$, and $\bm{J}$ the matrix of the $J_{pq}$. The first term
of $s(u)$ is the one-electron energy of the $\alpha$ (or $\beta$) electrons,
the second their same-spin Coulomb-minus-exchange interaction (the $p = q$
terms cancel because $J_{pp} = K_{pp}$), and the last term of
Eq.~\eqref{eq:hdd} is the Coulomb interaction between opposite-spin
electrons, which has no exchange contribution. Equation~\eqref{eq:hdd} is
the Slater--Condon diagonal element of Eq.~\eqref{eq:ham}. All other symbols
are listed in Table~\ref{tab:notation}.

\begin{table}
\caption{Notation.}\label{tab:notation}
\footnotesize\begin{tabular}{@{}ll@{}}
\toprule
Symbol & Meaning\\
\midrule
$n$, $N_\mathrm{occ}$ & number of active spatial orbitals; electrons per spin\\
$p,q,r,s$; $i,j$; $a,b$ & orbital indices; occupied; virtual\\
$E_\mathrm{c}$, $h_{pq}$, $(pq|rs)$ & core energy; one- and two-electron integrals\\
$J_{pq}$, $K_{pq}$ & Coulomb $(pp|qq)$ and exchange $(pq|qp)$ integrals\\
$u$, $v$ & half-strings ($n$-bit occupation patterns of one spin)\\
$x_p(u)$, $\bm{x}(u)$ & occupation of orbital $p$ in half-string $u$; occupation vector\\
$s(u)$ & one-spin energy of half-string $u$, Eq.~\eqref{eq:sa}\\
$D=(u,v)$, $D'$ & determinants (pairs of $\alpha$ and $\beta$ half-strings)\\
$H_{DD'}$, $H_{DD}$ & Hamiltonian matrix element; diagonal element, Eq.~\eqref{eq:hdd}\\
$\Aset$, $M$ & set of selected half-strings; its size\\
$\Vsp$, $d$ & variational space ($\Aset\times\Aset$ or spin-closed); its dimension, $d \le M^2$\\
$N_\mathrm{det}$ & dimension of the complete $S_z = 0$ determinant space\\
$E_S$, $\Psi_S$, $c_D$ & subspace energy, eigenvector and its coefficients\\
$E_\HF$, $E_\mathrm{var}$ & Hartree--Fock energy; final variational energy ($= E_S$)\\
$\Pool$, $P_\mathrm{max}$, $r_\mathrm{cand}$ & candidate pool; pool cap; maximum excitation rank to $\Aset$\\
$\nu_D$ & perturbative numerator, Eq.~\eqref{eq:nu}\\
$c^{(1)}_D$, $c^{(2)}_D$ & first-order and two-hop coefficient estimates, Eqs.~\eqref{eq:c1}, \eqref{eq:c2}\\
$W^{(0)}_{uv}$, $W_{uv}$ & initial and refinement pair weights\\
$F(\Aset)$, $\Delta F(u)$ & selection objective $\sum_{u,v\in\Aset} W_{uv}$; gain of adding $u$\\
$\Psi_1$, $\Nhop$ & first-order intermediate state; number of its determinants\\
$\lambda$ & level shift in the denominators\\
$\epsilon_c$, $\epsilon_w$, $\epsilon_2$ & coefficient, weight and PT2 screening thresholds\\
$\tau_\mathrm{imp}$, $n_\mathrm{diag}^\mathrm{max}$ & acceptance threshold; diagonalization budget\\
$n_\mathrm{LS}$, $f$, $k$ & local-search sweeps; partial-step fraction; number of differing half-strings\\
$w(u)$ & weight of half-string $u$ in $\Psi_S$, Eq.~\eqref{eq:wu}\\
$\hat{S}^2$, $\Ssq$, $\mu$ & total-spin operator; its expectation value; spin penalty\\
$n_\mathrm{open}$ & number of singly occupied orbitals of a configuration\\
$\hat{P}_\Vsp$ & projector onto $\Vsp$\\
$E_\mathrm{PT2}$ & Epstein--Nesbet second-order energy\\
\botrule
\end{tabular}
\end{table}

\subsection{Initial selection}\label{sec:m-init}

The initial set is chosen with Epstein--Nesbet~\cite{epstein1926,nesbet1955}
pair weights relative to HF,
\begin{equation}
W^{(0)}_{uv} = \frac{\bra{D_{uv}}\hat{H}\ket{\HF}^2}{H_{D_{uv}D_{uv}} - E_\HF},
\qquad D_{uv} = (u, v),
\label{eq:w0}
\end{equation}
where $u$ and $v$ range over the HF half-string and all its single and
double excitations. $W^{(0)}_{uv}$ is the magnitude of the Epstein--Nesbet
energy contribution of $D_{uv}$, whereas the refinement weights $W_{uv}$
below are squared coefficient estimates. For canonical RHF orbitals,
Brillouin's theorem and the Slater--Condon rules make $W^{(0)}$ nonzero only
for pairs of single excitations $i\to a$ and $j\to b$ (coupling $(ia|jb)$)
and for a double excitation $ij \to ab$ paired with HF (coupling
$(ia|jb) - (ib|ja)$); the implementation uses this structure. $\Aset_0$
maximizes $\sum_{u,v\in\Aset_0} W^{(0)}_{uv}$ with HF forced in, by greedy
addition followed by single-exchange local search until no exchange
increases the objective. When $M$ exceeds the number of candidates, the set
is padded with half-strings from the two-excitation neighbourhood of the
current set, in order of increasing $s(u)$.

\subsection{Pair-weight refinement}\label{sec:m-refine}

\paragraph{Candidate pool.} The pool $\Pool$ contains every half-string
within $r_\mathrm{cand}$ excitations of a half-string in $\Aset$. If
$|\Pool|$ exceeds $P_\mathrm{max}$, HF and $\Aset$ are always kept and the
remaining candidates are ranked by the heat-bath bound
$\max_{(i\to a)} \max_{jb} |(ia|jb)|$, where the first maximum runs over the
single excitations $i\to a$ that connect a half-string of $\Aset$ to the
candidate~\cite{holmes2016hci}; candidates reachable only by double
excitations receive zero and are ranked last, and ties are broken by the
integer value of the half-string.

\paragraph{First-order weights.} For each determinant $D = (u, v)$ with
$u, v \in \Pool$, the numerator
\begin{equation}
\nu_D = \sum_{D' \in \Vsp,\; D' \ne D,\; |c_{D'}| \ge \epsilon_c} H_{DD'} c_{D'}
\label{eq:nu}
\end{equation}
is accumulated over all single and double excitations from the significant
subspace determinants $D'$, separated into opposite-spin double, same-spin
double and single excitation channels. The first-order coefficient is
\begin{equation}
c^{(1)}_D = -\frac{\nu_D}{\max\!\left(H_{DD} - E_S,\, \lambda\right)},
\label{eq:c1}
\end{equation}
where the level shift $\lambda$ prevents near-zero or negative denominators.
Determinants already in the subspace receive their exact weight $|c_D|^2$,
and weights below $\epsilon_w$ are dropped, so that $W$ is a sparse
$|\Pool|\times|\Pool|$ matrix.

\paragraph{Two-hop weights.} First-order weights reach only determinants
within two excitations of the subspace. In the two-hop score, the $\Nhop$
external determinants with the largest $|c^{(1)}_D|$ form
$\ket{\Psi_1} = \sum_D c^{(1)}_D\ket{D}$ with signed coefficients, and
\begin{equation}
c^{(2)}_D = -\frac{\nu_D + \bra{D}\hat{H}\ket{\Psi_1}}
{\max\!\left(H_{DD} - E_S,\, \lambda\right)},
\qquad W_{uv} = \left(c^{(2)}_{(u,v)}\right)^2 ,
\label{eq:c2}
\end{equation}
where the diagonal term $D' = D$ is excluded from $\bra{D}\hat{H}\ket{\Psi_1}$
as in Eq.~\eqref{eq:nu}. This is one Jacobi step of the
configuration-interaction equations outside the subspace and reaches
determinants up to four excitations from it.

\paragraph{Proposal and acceptance.} A new set $\Aset'$ with $|\Aset'| = M$
maximizes $F(\Aset') = \sum_{u,v\in\Aset'} W_{uv}$ by greedy selection with
HF forced, followed by at most $n_\mathrm{LS}$ sweeps of single-exchange
local search. In both steps, the gain of a half-string $u$ with respect to a
set $\mathcal{B}$ is
\begin{equation}
\Delta F(u\,|\,\mathcal{B}) = W_{uu} + \sum_{v\in\mathcal{B}} \left(W_{uv} + W_{vu}\right).
\label{eq:gain}
\end{equation}
The new subspace is diagonalized, warm-started from the projection of the
current eigenvector, and $\Aset'$ is accepted if
$E_S(\Aset') < E_S(\Aset) - \tau_\mathrm{imp}$. Otherwise, partial steps
are tried. Let $k$ be the number of half-strings in
$\Aset\setminus\Aset'$ other than HF (equal to the number in
$\Aset'\setminus\Aset$). For $f = 1/2, 1/4, 1/8, 1/16$ in turn, a partial
step replaces $k_f = \max(1, \mathrm{round}(f k))$ half-strings (each
distinct $k_f < k$ is tried once): the $k_f$ incoming half-strings of
$\Aset'\setminus\Aset$ with the largest gain $\Delta F(u\,|\,\Aset')$ replace
the $k_f$ outgoing half-strings of $\Aset\setminus\Aset'$ with the smallest
current weight
\begin{equation}
w(u) = \sum_{D \in \Vsp,\, D \ni u} |c_D|^2 ,
\label{eq:wu}
\end{equation}
where $D \ni u$ means that $u$ is the $\alpha$ or the $\beta$ half-string of
$D$ and a determinant $(u, u)$ is counted once. The HF half-string is never
removed, so $|\Aset| = M$ is preserved. The loop terminates when no proposal
or partial step is accepted, or when the budget of
$n_\mathrm{diag}^\mathrm{max}$ diagonalizations, which includes rejected
trials, is exhausted; a trial is only started if its cost fits in the
remaining budget.

\subsection{Nested sequences in $M$}\label{sec:m-nested}

For a sequence of increasing $M_k$, the start set of $M_k$ contains all
half-strings of the optimized set at $M_{k-1}$, forced, plus
$M_k - M_{k-1}$ half-strings added by greedy maximization of $F$ under the
two-hop pair weights of the final $M_{k-1}$ eigenvector, computed on the
uncapped rank-2 pool of the previous set. The previous eigenvector is
projected into the new subspace as the starting vector. Refinement at $M_k$
may then exchange any half-string except HF. Table~\ref{tab:runs} lists
which calculations are nested.

\subsection{Spin closure at fixed dimension}\label{sec:m-spin}

With spin closure, the subspace for a set $\Aset$ is built in three steps.
(1) Each determinant $D \in \Aset\times\Aset$ receives a ranking weight,
either $|c_D|^2$ from a ground-state calculation in $\Aset\times\Aset$ or,
during refinement, $|c_D|^2$ of the current eigenvector where $D$ is in the
current space and $W$ otherwise, which avoids a second diagonalization per
trial. (2) Determinants are grouped into spatial configurations, defined by
their doubly and singly occupied orbitals, and configurations are ranked by
summed weight. (3) Configurations are added in this order together with all
their $S_z = 0$ recouplings, $\binom{n_\mathrm{open}}{n_\mathrm{open}/2}$
determinants, whenever they fit in the budget $M^2$; configurations that do
not fit are skipped and the next one is tried. The resulting $\Vsp$
satisfies $|\Vsp| \le M^2$ and is closed under $\hat{S}^2$, so every
eigenvector of $\hat{H}$ in $\Vsp$ is a spin eigenstate. Recouplings can
contain half-strings that are not in $\Aset$, so $\Vsp$ is in general not a
subset of $\Aset\times\Aset$. The singlet is selected with a penalty
$\mu \hat{S}^2$ added to $\hat{H}$, with $\mu$ doubled (at most three times)
if $\Ssq$ differs from the target by more than $10^{-3}$. Because
$\hat{S}^2$ commutes with $\hat{H}$ and with the projector onto $\Vsp$, the
result is an exact eigenpair of $\hat{H}$ in $\Vsp$, and the energy reported
is $\bra{\Psi_S}\hat{H}\ket{\Psi_S}$. $\Ssq$ is evaluated exactly for the
final eigenvector.

\subsection{Eigensolver and Hamiltonian backend}\label{sec:m-diag}

Subspace Hamiltonians are applied on the GPU with Fulqrum~\cite{fulqrum}.
The lowest eigenpair is computed
with SciPy~\cite{virtanen2020scipy}. The spin penalty is applied as a
matrix-free $\hat{S}^2$ operator. For every space, the Hamiltonian diagonal
returned by the backend is compared with Eq.~\eqref{eq:hdd} (tolerance
$10^{-8}$~\Eh{}), which also verifies the row order. Before PT2, the final
eigenpair is verified with an independent Slater--Condon implementation
(Section~\ref{sec:m-pt2}).

\subsection{Epstein--Nesbet perturbation theory}\label{sec:m-pt2}

For the final eigenpair $(E_\mathrm{var}, \Psi_S)$ on $\Vsp$, the
second-order energy is
\begin{equation}
E_\mathrm{PT2} = \sum_{D \notin \Vsp}
\frac{\left(\sum_{D'\in\Vsp}^{(\epsilon_2)} H_{DD'} c_{D'}\right)^2}{E_\mathrm{var} - H_{DD}},
\label{eq:pt2}
\end{equation}
where terms with $|H_{DD'} c_{D'}| < \epsilon_2$ are discarded before
summation, as in deterministic heat-bath PT2~\cite{holmes2016hci,sharma2017shci}.
Because $\hat{H}$ changes at most two electrons, every external determinant
connected to $\Vsp$ has both half-strings within two same-spin excitations of
the half-strings occurring in $\Vsp$; this complete, uncapped pool is
enumerated, so the only approximation is $\epsilon_2$. Before PT2, the
residual $\lVert \hat{P}_\Vsp(\hat{H} - E_\mathrm{var})\Psi_S\rVert$ and the
deviation of the Rayleigh quotient from $E_\mathrm{var}$ are evaluated with
the same code; the calculation is aborted if either exceeds $10^{-4}$~\Eh{},
and an external determinant with $|E_\mathrm{var} - H_{DD}| < 10^{-8}$~\Eh{}
is treated as an intruder and aborts the calculation rather than being
level-shifted. For all calculations with PT2 reported here, the residual is
below $2\times10^{-6}$~\Eh{}, and for the S- and I-setting runs the
Rayleigh-quotient deviation is below $3\times10^{-12}$~\Eh{}.

\subsection{Computational details}\label{sec:m-details}

The coronene Hamiltonian is that of Ref.~\cite{piccinelli2025sqdrift}
(core energy $-863.32961$~\Eh{}), and the \FeTwo{} and \FeFour{}
Hamiltonians are those of Refs.~\cite{sharma2014fes,li2017spmps} used in
Ref.~\cite{robledo2025sqd}. \Ntwo{} integrals were computed with
PySCF~\cite{sun2026pyscf}, which was also used for the RHF and CISD energies
of \FeTwo{} and \FeFour{}. SqDRIFT circuits were executed on
\texttt{ibm\_boston} with $1.8\times10^6$ shots per system. Common \psci{}
parameters are $r_\mathrm{cand} = 2$, $\epsilon_c = 10^{-4}$,
$\epsilon_w = 10^{-12}$, $\lambda = 0.05$~\Eh{}, two-hop scoring,
$n_\mathrm{LS} = 5$, $n_\mathrm{diag}^\mathrm{max} = 50$, $f \in \{1/2, 1/4, 1/8, 1/16\}$, $\mu = 1$ and
$\epsilon_2 = 10^{-8}$~\Eh{}; spin-closure ranking weights are estimated from
the pair weights during refinement. The three settings used for
$P_\mathrm{max}$ and $\Nhop$ (standard, S; intermediate, I; extended, E) and
the run-specific parameters are listed in Table~\ref{tab:runs}. Hamiltonian
construction and diagonalization were performed on a single NVIDIA A100 GPU
with 80~GB of memory.

\begin{table}
\caption{Run-specific \psci{} settings. Settings S, I and E differ in the
pool cap $P_\mathrm{max}$ and the number of two-hop intermediates $\Nhop$.
Tolerances are ARPACK convergence tolerances for refinement trials and for
the final solve.}\label{tab:runs}
\footnotesize\begin{tabular}{@{}lllccccc@{}}
\toprule
System & $M$ & Setting & $P_\mathrm{max}$ & $\Nhop$ & $\tau_\mathrm{imp}$ (\Eh) & Tolerance & Nested\\
\midrule
Coronene & 1000--5000$^a$ & S & 5000 & $2\times10^4$ & $10^{-5}$ & $10^{-5}$/$10^{-8}$ & no\\
Coronene & 5000 & E & none & $2\times10^5$ & $10^{-6}$ & $10^{-6}$/$10^{-9}$ & yes\\
\Ntwo{} & 5000--9000$^a$ & I & $10^4$ & $5\times10^4$ & $10^{-5}$ & $10^{-5}$/$10^{-8}$ & yes\\
\Ntwo{} & 5000, 6000, 8000$^b$ & E & none & $2\times10^5$ & $10^{-6}$ & $10^{-6}$/$10^{-9}$ & yes\\
\FeTwo{} & 1000--4000 & S & 5000 & $2\times10^4$ & $10^{-5}$ & $10^{-5}$/$10^{-8}$ & yes\\
\FeTwo{} & 5000 & I & $10^4$ & $5\times10^4$ & $10^{-5}$ & $10^{-5}$/$10^{-8}$ & no\\
\FeFour{} & 1000, 2000 & S & 5000 & $2\times10^4$ & $10^{-6}$ & $10^{-6}$/$10^{-9}$ & no\\
\FeFour{} & 5000 & S & 5000 & $2\times10^4$ & $10^{-5}$ & $10^{-5}$/$10^{-8}$ & no\\
\FeFour{} & 3000, 4000 & E & $5\times10^4$ & $2\times10^5$ & $10^{-6}$ & $10^{-6}$/$10^{-9}$ & yes\\
\botrule
\end{tabular}
\footnotetext[a]{Product-space and spin-closed runs, used for the
spin-purity comparison.}
\footnotetext[b]{Part of a nested sequence $M = 2000$--8000; $M = 5000$, 6000
and 8000 are reported.}
\end{table}

\clearpage
\bibliography{psci_refs}

\end{document}